\documentclass[aps,prl,reprint]{revtex4-2}
\usepackage{lipsum}
\usepackage{newtxtext}
\usepackage[notext]{stix2}
\usepackage{amsmath,amssymb}
\usepackage{bm}
\usepackage{physics}
\usepackage{graphicx}
\usepackage[caption=false]{subfig}
\usepackage{diagbox,eqparbox,hhline}
\usepackage{babel}
\usepackage{comment}
\usepackage{soul}
\usepackage{xcolor}
\usepackage{lineno}
\usepackage[colorlinks=true,citecolor=blue,
    linkcolor=blue, urlcolor=blue]{hyperref}
\begin{document}

\title{Continuous Transition to Two-Velocity Kinetics in a Dissipative Quantum Lattice Gas}
\date\today
\author{Hossein Hosseinabadi}
\email{hossein@pks.mpg.de}
\affiliation{Max Planck Institute for the Physics of Complex Systems, 01187 Dresden, Germany}

\author{Roderich Moessner}
\affiliation{Max Planck Institute for the Physics of Complex Systems, 01187 Dresden, Germany}

\begin{abstract}
We show that the long-time relaxation of a one-dimensional quantum lattice gas subject to two-body losses exhibits two asymptotic regimes as the hopping strength is varied. Strikingly, the transition between these exhibits hallmarks of the phenomenology of an equilibrium phase 
transition: a continuous order-parameter onset, spontaneous
symmetry breaking, and domain coarsening. Below the transition, the velocity
distribution narrows around zero and the density decays as
$n\sim t^{-1/2}$. Above it, a bimodal distribution emerges,
with particles concentrating around two opposite nonzero
velocities, producing an effective two-velocity gas with
$n\sim t^{-1}$. The asymptotic mean-square velocity serves
as an order parameter, growing continuously as
$\langle v^2\rangle_\infty\sim(J-J_c)^{1/2}$.
This originates from the interplay of quantum
fluctuations and lattice effects, which makes velocity-space
inhomogeneities self-reinforcing above the transition.
In the presence of spatially uniform velocity fluctuations,
the symmetry between left and right movers is spontaneously
broken, selecting a single velocity globally and restoring
$n\sim t^{-1/2}$. Spatially varying fluctuations instead
lead to the formation of domains with opposite velocities.
In this case, domain coarsening and collisions dominate
the relaxation, yielding a density decay consistent
with $n\sim t^{-1}$.
\end{abstract}

\maketitle

The combination of coherent quantum dynamics and dissipation can lead to
collective behavior with no equilibrium counterpart~\cite{Sieberer_2025}. Quantum
reaction-transport systems provide a natural setting for exploring this interplay, as particles propagate coherently while undergoing irreversible reactions. Experiments with ultracold atoms and molecules have brought these systems into focus, offering control over particle motion, confinement, and reactions~\cite{Syassen_2008,Ospelkaus_2010,Ni_2010}.
These developments raise the fundamental question of how quantum
effects, modify the universal properties of long-time relaxation compared to classical systems~\cite{Privman_1997,Hinrichsen,Tauber_2005,delRazo_RMP2026}. Such quantum effects include coherent particle propagation
and the measurement backaction associated with local losses, which can suppress further reactions through the continuous quantum Zeno effect~\cite{Syassen_2008,Garcia-Ripoll_2009}.

Much theoretical work has focused on regimes of small system sizes~\cite{vanHorssen_2015}, few particles~\cite{Marche_2024}, or weak losses, where loss processes occur slowly compared with
coherent dynamics.
This separation of timescales suggests using descriptions based on kinetic equations and time-dependent generalized Gibbs ensembles~\cite{Lange_GGE2018,Bouchoule_twobody2020,Rossini_2021,Rosso_2023,Perfetto_2023,Rowlands_2024}. Recently, Ref.~\cite{Hosseinabadi_2026} investigated how fluctuations modify the universality of quantum reaction-transport systems in the continuum limit. For binary annihilation, it was shown that fluctuations dominate the asymptotic kinetics at and below the critical dimension $d_c=2$, even for arbitrarily weak
finite loss. In one dimension, they lead the density to decay as
$n(t)\sim t^{-1/2}$, while at $d=2$ they produce logarithmic
corrections to mean-field scaling. A related kinetic formulation was developed in
Ref.~\cite{mikheev2026viscous}, with emphasis on loss-induced hydrodynamic
transport in a three-dimensional nondegenerate gas. These results concern the continuum limit, where
particles have an approximately quadratic energy dispersion, leaving open the question how the full lattice band structure affects the asymptotic kinetics.

\begin{figure*}[!t]
    \includegraphics{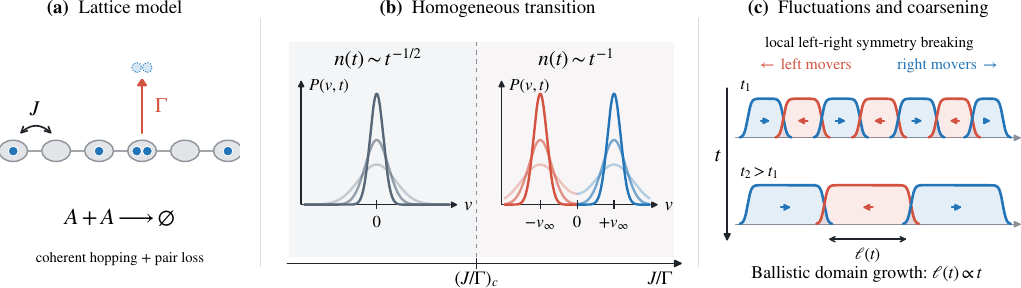}
    \caption{\label{fig:cartoon}(a) Schematic of bosons hopping on a one-dimensional lattice with amplitude $J$
and undergo on-site pair loss with strength $\Gamma$.
(b) Dynamical regimes across the critical hopping $J_c$. For $J<J_c$, the normalized velocity distribution $P(v,t)$ narrows around zero and the density follows $n(t)\sim t^{-1/2}$.
Above $J_c$, it develops peaks near $\pm v_\infty$ and yields $n(t)\sim t^{-1}$.
Darker curves indicate later times. Red and blue denote the negative- and
positive-velocity sectors, respectively.
(c) Schematic effect of spatial fluctuations above $J_c$: local breaking of
the left-right symmetry produces domains of left-moving (red) and right-moving (blue) particles. Encounters between opposite-moving domains lead to ballistic coarsening.}
\end{figure*}

Here, we address this question for bosons on a one-dimensional lattice
subject to two-body loss [Fig.~\ref{fig:cartoon}(a)]. Retaining the full
lattice dispersion within the renormalized kinetic theory of
Ref.~\cite{Hosseinabadi_2026}, we find a transition between two dynamical
regimes [Fig.~\ref{fig:cartoon}(b)]. Starting from a uniform momentum
distribution, the surviving population concentrates near zero velocity below
a critical hopping $J_c$, and the density decays as $n(t)\sim t^{-1/2}$.
Above $J_c$, the distribution becomes bimodal, selecting two opposite
nonzero velocities and forming an effective two-velocity gas with
$n(t)\sim t^{-1}$. The asymptotic mean-square velocity provides an order
parameter that turns on continuously at the transition, which originates
from a kinetic bifurcation that seeds self-reinforcing velocity-space inhomogeneities. Spatially uniform velocity fluctuations spontaneously break the symmetry between left- and right-movers, and destabilize the homogeneous bimodal state by
selecting one of the two velocity signs, restoring $n(t)\sim t^{-1/2}$. Once spatially non-uniform fluctuations are included, the symmetry between left- and right-moving particles is broken locally. The latter leads to the coarsening dynamics of the domains~[Fig.~\ref{fig:cartoon}c]. Pair losses between the domains then dominate the losses within them, and yield a decay consistent with $n(t)\sim t^{-1}$.

\emph{Model---}We consider bosons hopping on a one-dimensional lattice and undergoing on-site pair annihilation. The density matrix obeys the Lindblad master equation \cite{Breuer_2007}
\begin{align}
 \partial_t\rho&=-i[H,\rho]
 +\sum_j\left(L_j\rho L_j^\dagger
 -\frac{1}{2}\{L_j^\dagger L_j,\rho\}\right),
 \label{eq:master}\\
 H&=-J\sum_j\left(\psi_j^\dagger\psi_{j+1}+\mathrm{H.c.}\right),
 \qquad L_j=\sqrt{\Gamma}\,\psi_j^2 .
 \label{eq:model}
\end{align}
This model has been studied in various limits and spatial
dimensions~\cite{Bouchoule_twobody2020,Rossini_2021,Rosso_2023,Riggio_twobody2023,Rowlands_2024,Marche_2024,Hosseinabadi_2026}.
In particular, Ref.~\cite{Hosseinabadi_2026} showed that, for finite loss strength, fluctuations govern the long-time kinetics at and below two dimensions, leading to density decay that differs from the mean-field prediction. Here we retain the full lattice dispersion and show that the interplay of fluctuations and lattice effects induces a transition between two regimes with distinct asymptotic decay laws.

\emph{Kinetic Theory---}We employ the approach of Ref.~\cite{Hosseinabadi_2026}, which accounts for repeated encounters
of particle pairs, and extend it to the lattice limit. For the lattice
dispersion $\epsilon_k=-2J\cos k$, we define the dimensionless group velocity
$v_k=\partial_k\epsilon_k/2J=\sin k$, which we refer to simply as the velocity.
Modes with the same velocity have identical fractional loss rates and therefore
remain equally populated if their initial occupations are equal. We can thus
introduce
$n(v,x,t)=n_{k_v}(x,t)+n_{\pi-k_v}(x,t)$, with $k_v=\arcsin v$.
The resulting generalized Boltzmann equation is (see End Matter)
\begin{multline} \label{eq:kinetic_velocities}
 (\partial_t+2Jv\partial_x)n(v,x,t)
 =\\-n(v,x,t)\int_{-1}^{+1}
 \frac{K(v-v')n(v',x,t)}{\sqrt{1-v'^2}}\frac{dv'}{2\pi},
\end{multline}
where the renormalized reaction kernel is
\begin{equation}\label{eq:kernel}
 K(v-v')=\frac{4\Gamma|v-v'|^2}
 {(\Gamma/2J+|v-v'|)^2},
\end{equation}
and the Jacobian factor $1/\sqrt{1-v'^2}$ reflects the velocity density of states.
The local density is accordingly
\begin{equation}\label{eq:n_vs_nv}
 n(x,t)=\int_{-1}^{+1}\frac{n(v,x,t)}{\sqrt{1-v^2}}\frac{dv}{2\pi}.
\end{equation}
For now, we consider homogeneous states such that $n(v,x,t)=n(v,t)$, and will discuss the role of inhomogeneities later. When only low-momentum modes are initially populated, the dispersion is approximately quadratic and the velocity density of states is nearly constant. For relative velocities $\abs{v-v'}\ll\Gamma/J$, the reaction kernel is also quadratic, and Eq.~\eqref{eq:kinetic_velocities} reduces to
\begin{equation}
 \partial_t n(v,t)\simeq
 -\Gamma_\mathrm{Zeno}\,n(v,t)
 \int\abs{v-v'}^2\,n(v',t)\,\frac{\dd v'}{2\pi},
 \label{eq:kinetic_cont}
\end{equation}
where $\Gamma_\mathrm{Zeno}=16J^2/\Gamma$ is the Zeno-suppressed reaction rate, recovering the continuum limit of
Ref.~\cite{Hosseinabadi_2026}. Retaining the full lattice dispersion introduces a strongly velocity-dependent density of states through the Jacobian in Eq.~\eqref{eq:kinetic_velocities}. The reaction kinetics therefore depend not only on the renormalized reaction kernel but also on the number of available modes near each velocity. As we show below, this can change the universal long time behavior.

 \begin{figure}[!b]
 \centering
 \hspace{-20pt}\includegraphics[trim={0 8 0 0},clip]{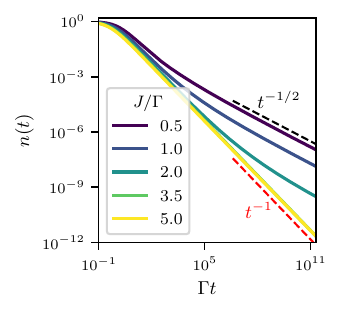}
 \caption{\label{fig:density}
 Total density from numerical solutions of Eq.~\eqref{eq:kinetic_velocities} Below $J_c/\Gamma \simeq 3.23$, $n(t)\sim t^{-1/2}$, while above $J_c$, $n(t)\sim t^{-1}$. Dashed lines indicate the asymptotic scalings.}
\end{figure}

\begin{figure*}[t]
 \centering
 \includegraphics{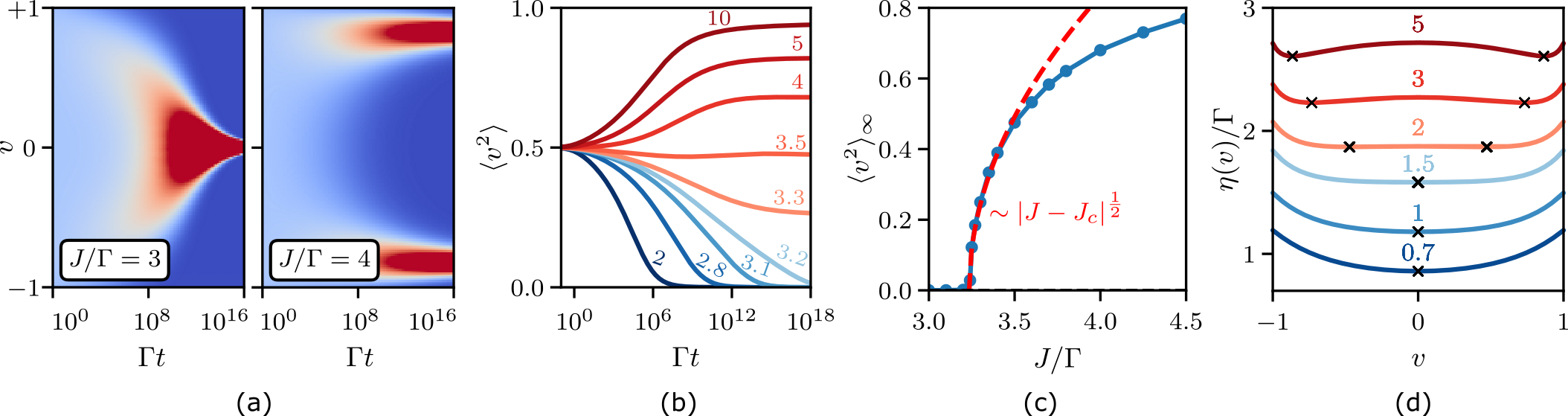}
 \caption{\label{fig:transition} (a) Evolution of the normalized velocity distribution $n(v,t)/n(t)$ from a uniform, spatially uncorrelated state, obtained by numerically solving Eq.~\eqref{eq:kinetic_velocities}. For $J<J_c$, it narrows toward $v=0$ and for $J>J_c$, persistent finite-velocity peaks emerge. The maximum of the colormap is $3.0$. (b) Mean-square velocity from numerical solutions of Eq.~\eqref{eq:kinetic_velocities},
vanishing for $J<J_c$ and approaching a finite value for $J>J_c$.
(c) Its asymptotic value. A near-critical linear fit of
$\langle v^2\rangle_\infty^2$ gives $J_c/\Gamma\simeq 3.23$. The dashed
line shows the square-root scaling. (d) Integrated rate $\eta(v)$ from
Eq.~\eqref{eq:eta}. Its minimum at $v=0$ splits into two finite-velocity minima
(crosses) as $J/\Gamma$ increases.}
\end{figure*}

\emph{Dynamical transition---}We first examine the average density by numerically solving Eq.~\eqref{eq:kinetic_velocities} from an initially uniform momentum distribution, $n_k(0)=n(v,0)/2=1$. Figure~\ref{fig:density} reveals two distinct late-time scaling regimes. Below a critical hopping
strength $J_c/\Gamma\simeq3.23$, the density ultimately follows the continuum behavior~\cite{Hosseinabadi_2026},
\begin{equation}
 n(t)\sim t^{-1/2},\qquad J<J_c,
 \label{eq:lowphase}
\end{equation}
characteristic of fluctuation-dominated relaxation. As in the continuum, a transient regime with $n(t)\sim t^{-1}$ can precede this asymptotic decay. In the continuum, however, the $t^{-1/2}$ scaling is recovered for any finite loss strength, whereas on the lattice the crossover time diverges as $J\to J_c^{-}$. Above $J_c$, the asymptotic decay instead follows
\begin{equation}
 n(t)\sim t^{-1},\qquad J>J_c.
 \label{eq:highphase}
\end{equation}
Lattice effects thus change not merely a timescale or prefactor, but the universal long-time scaling.

The density decay alone does not establish the existence of a transition. An apparent asymptotic $t^{-1}$ regime could instead reflect a crossover to $t^{-1/2}$ beyond numerically accessible times. Below, we examine the evolving velocity distribution and a dynamical order parameter to provide independent evidence for the transition and explain the origin of the two decay laws.

\emph{Velocity bimodality---}Figure~\ref{fig:transition}(a) shows the evolution of the normalized distribution
$n(v,t)/n(t)$ for several values of $J$. Below $J_c$, the distribution
narrows around $v=0$ and the small-velocity expansion of
Eq.~\eqref{eq:kinetic_velocities} recovers the continuum
equation~\eqref{eq:kinetic_cont}, which yields
$n(t)\sim t^{-1/2}$ with a shrinking width
\cite{Rossini_2021,Rosso_2023,Gerbino_2024,Hosseinabadi_2026}.
Above $J_c$, the distribution instead develops two narrowing peaks near
$v=\pm v_\infty$, corresponding to populations with opposite velocities, whose asymptotic speed $v_\infty$ depends on $J$.

The asymptotic density decay in the bimodal regime can be understood by decomposing the distribution as
$n(v,t)=n_+(v,t)+n_-(v,t)$, where $n_\pm(v,t)$ are packets localized near $\pm v_\infty$. Substituting this decomposition into Eq.~\eqref{eq:kinetic_velocities} yields two decay channels,
\begin{equation}
 \partial_t n_\pm(v,t)\simeq
 \mathcal{I}^{\mathrm{intra}}_{\pm}[n]+\mathcal{I}^\mathrm{inter}_{\pm}[n],
 \label{eq:ndot_decomp}
\end{equation}
For sufficiently narrow packets, the intrapacket loss is given by
\begin{equation}
 \mathcal{I}_{\pm}^\mathrm{intra}[n]\simeq
 -\frac{\Gamma_\mathrm{Zeno}}{\sqrt{1-v_\infty^2}}\,
 n_\pm(v,t)\int\abs{v-v'}^2\,n_\pm(v',t)\,
 \frac{\dd v'}{2\pi},
 \label{eq:I_++}
\end{equation}
where we have expanded the kernel at small relative velocities and evaluated the density-of-states factor at the packet center. The second channel describes interpacket annihilation
\begin{multline}
 \mathcal{I}^\mathrm{inter}_{\pm}[n]\simeq
 -n_\pm(v,t)\int
 \frac{\mathcal K(v-v')\,n_{\mp}(v',t)}
 {\sqrt{1-v'^2}}\,\frac{\dd v'}{2\pi}\\
 \simeq-\mathcal K(2v_\infty)\,n_\pm(v,t)\,
 n_\mp(t).
 \label{eq:I_+-}
\end{multline}
 In the second line, we have evaluated the kernel at the relative velocity between the packet centers. The observed change in the scaling of the density relaxation then follows from Eqs.~\eqref{eq:I_++}~and~\eqref{eq:I_+-}. As the packets narrow over time, the annihilation of pairs within the same packet is suppressed by the quadratic dependence on relative velocity in Eq.~\eqref{eq:I_++}, whereas the annihilation rate between different packets does not depend on the width of the packets, which  therefore dominates the long-time density decay. For a precisely symmetric distribution $n_+(t)=n_-(t)=n(t)/2$, we thus get $\partial_t n\simeq -\mathcal K(2v_\infty)\,n^2/2$. This mass-action law yields $n(t)\sim t^{-1}$, consistent with our numerical observations. Deviations from a symmetric distribution change the above picture at long times and  require the inclusion of spatial fluctuations in the analysis, as  discussed below.

\begin{figure*}[!t]
    \centering
    \includegraphics{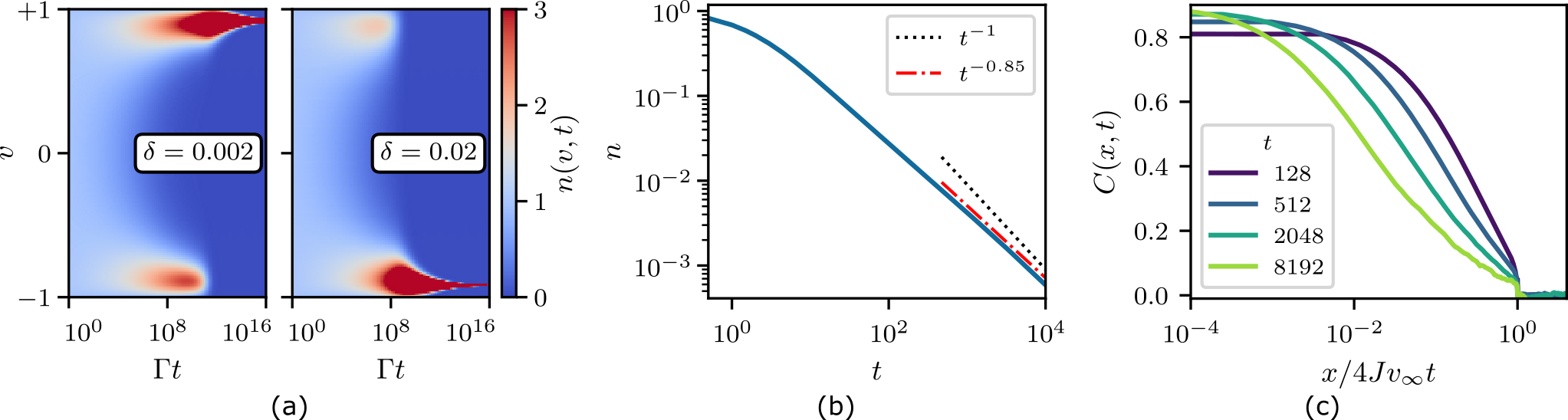}\vspace{-5pt}
    \caption{(a) Normalized velocity distribution at $J/\Gamma=5$, obtained
by numerically solving Eq.~\eqref{eq:kinetic_velocities} for two random initial states with different inhomogeneity amplitudes. Fluctuations destabilize the bimodal profile and select one velocity. (b) Ensemble-averaged density and (c) Correlation  of the local left-right imbalance [Eq.~\eqref{eq:correlator}] as a function of the rescaled distance $x/4Jv_\infty t$, obtained from averaging over 250 numerical solutions of Eq.~\eqref{eq:ndot_decomp}
with random real- and velocity-space initial states.}
    \label{fig:panel_coarse}
\end{figure*}

\emph{Order parameter---}The two asymptotic regimes can be distinguished by the mean-square velocity, which serves as a dynamical order parameter,
\begin{equation}
 \langle v^2(t)\rangle=
 \frac{1}{n(t)}\int_{-1}^{+1}
 \frac{v^2\,n(v,t)}{\sqrt{1-v^2}}\,\frac{\dd v}{2\pi}.
\end{equation}
Figure~\ref{fig:transition}(b) shows that $\langle v^2(t)\rangle$ tends to zero below $J_c$ but
approaches a finite asymptotic value above it. This value grows continuously from zero upon crossing the
transition~[Fig.~\ref{fig:transition}(c)], consistent with the scaling
\begin{equation}
 \langle v^2\rangle_\infty\propto(J-J_c)^\beta,
 \qquad \beta\simeq\frac{1}{2},
 \label{eq:beta}
\end{equation}
with $J_c/\Gamma \simeq 3.23$. The transition thus manifests in three mutually consistent observables: the asymptotic velocity profile, the onset of a finite mean-square velocity, and the density decay exponent. Its lattice origin is evident from the absence of such a transition for a quadratic dispersion, for which the long-time dynamics instead follow Eq.~\eqref{eq:lowphase}.

\emph{Origin of transition---}At early times, $n(v,t)$ is nearly uniform, so velocity-dependent loss arises
from the reaction kernel and the velocity density of states. We characterize
it by the uniformly integrated rate
\begin{equation}\label{eq:eta}
 \eta(v)=\int_{-1}^{+1}
 \frac{\mathcal K(v-v')}{\sqrt{1-v'^2}}\frac{\dd v'}{\pi}.
\end{equation}
Figure~\ref{fig:transition}(d) shows that its minimum lies at $v=0$ for
$J/\Gamma\lesssim1.6$ and splits into two finite-velocity minima above this
threshold. Since the early-time evolution obeys approximately
$\partial_t n(v,t)\simeq-\eta(v)n(t)n(v,t)$, these minima identify the
slowest-decaying modes.

This bifurcation results from the interplay between the saturating reaction
kernel and the lattice density of states, which is enhanced near $|v|=1$.
At small $J/\Gamma$, the quadratic kernel favors particles near $v=0$.
At larger $J/\Gamma$, particles closer to the velocity edges have more nearly
co-moving partners and therefore lower loss rates, shifting the minima away
from zero. The bifurcation seeds finite-velocity peaks but does not by itself establish
long-time bimodality: the dynamical transition occurs at roughly twice the
bifurcation threshold. Shallow minima produce transient peaks, whereas deeper
minima generate occupation differences that reinforce the peaks and sustain
the bimodal state. Although the homogeneous bimodal state is symmetric, inhomogeneities favor one of the two velocity packets at long times. This
spontaneous breaking of the left-right symmetry is analogous to that in
second-order phase transitions~\cite{Kardar_2007}, as discussed below.

\emph{Fluctuations and coarsening---}We first consider velocity-space inhomogeneities while retaining spatial
uniformity, taking $n(v,0)=n_0+\delta n_0(v)$ with
$\delta n_0(v)\in[-\delta,\delta]$. Figure~\ref{fig:panel_coarse}(a) shows
numerical solutions of Eq.~\eqref{eq:kinetic_velocities} for two values of
$\delta$. Increasing $\delta$ shortens the bimodal transient and produces an
asymmetric single-packet state. From Eqs.~\eqref{eq:I_++}
and~\eqref{eq:I_+-}, an initial imbalance causes the smaller packet to be
depleted first by interpacket loss. The remaining packet then decays through
the intrapacket channel, restoring $n(t)\sim t^{-1/2}$. Thus, velocity-space
fluctuations break the left-right symmetry and destabilize the asymptotic
$t^{-1}$ decay of the homogeneous state.

We then allow the initial distribution to vary in both position and velocity.
Because annihilation between opposite-moving packets is faster than within a
packet, the system forms domains dominated by either left or right movers.
Encounters between opposite domains then drive their annihilation and the
growth of single-velocity regions. This resembles phase coarsening
dynamics~\cite{Onuki_2002} and segregation in the reaction
$A+B\to\emptyset$~\cite{LeeCardy_1995}. Whether the long-time relaxation is
controlled by intradomain loss or interdomain reactions is not evident: while the
latter is faster, it becomes rare as domains grow. Numerically solving Eq.~\eqref{eq:kinetic_velocities} for spatially inhomogeneous states, including the streaming term $\propto \partial_x n$, becomes computationally demanding at long times. The two-velocity approximation in Eq.~\eqref{eq:ndot_decomp}, however, allows efficient numerical solution starting from spatially non-uniform initial densities. An analytical procedure, which only ignores the deviation of the velocities from $\pm v_\infty$ in the streaming term based on the narrowness of the distribution near the mean velocities, enables efficient numerical integration and is discussed in the End Matter. Below we report only the results.

We initialize the system with $n_\pm(x,0)=0.5\pm\delta n_0(x)$, where $\delta n_0(x)$ is drawn independently and uniformly from $[-0.5,0.5]$ in each initial disorder cell, together with a Gaussian velocity distribution. The later is motivated by the fact that the velocity distribution always becomes Gaussian over time (see End Matter). This preparation introduces an unbiased local imbalance while maintaining a spatially uniform total density. Without streaming, interpacket reactions deplete the local minority population, leaving intrapacket losses to govern the asymptotic decay, $n\sim t^{-1/2}$. This law therefore provides a baseline for assessing the role of domain dynamics. Figure~\ref{fig:panel_coarse}(b) shows the density averaged over disorder realizations. The effective decay exponent exceeds $0.8$ over the late-time window shown, substantially above the isolated-packet value $1/2$. Reactions between counter-propagating populations thus remain important over the accessible times. The exponent increases slowly with time and remains compatible with asymptotic $t^{-1}$ decay, although our data do not establish its limiting value.

To characterize the developing spatial structure, we consider the normalized correlation function of the local imbalance $d(x,t)=n_+(x,t)-n_-(x,t)$,
\begin{equation}\label{eq:correlator}
 C(x,t)=\frac{\langle d(y,t)\,d(y+x,t)\rangle}
 {\langle d(y,t)^2\rangle},
\end{equation}
where the brackets denote averages over $y$ and initial realizations. Figure~\ref{fig:panel_coarse}(c) shows 
$C(x,t)$ at different times. The correlation fronts collapse once the distance is rescaled
by $4Jv_\infty t$, consistent with ballistic spreading of
correlations. This reflects the counterpropagation of the
two populations, whose velocities $\pm2Jv_\infty$ give a
relative speed of $4Jv_\infty$.

\emph{Conclusions---}We have shown that the interplay of quantum fluctuations and lattice effects induces a dynamical transition in a dissipative one-dimensional Bose gas, changing both the asymptotic density decay and the velocity distribution of the surviving particles. We further argued that fluctuations lead to the segregation of left and right moving particles, which in turn leads to coarsening dynamics in the system. In our analysis, the relevant features of the lattice dispersion include its van Hove points, where the group velocity vanishes, and its velocity extrema. Promising extensions include higher-dimensional systems with different lattice geometries and richer band structures, as well as other reaction channels, such as higher-body annihilation and coagulation~\cite{Hinrichsen,delRazo_RMP2026}. The predictions can be tested in cold-atom experiments in optical lattices.

\begin{acknowledgments}
\emph{Acknowledgments---}This work was supported in part by the Deutsche Forschungsgemeinschaft via the cluster of excellence ct.qmat (EXC 2147, project ID 390858490) and FOR 5522 (project ID 499180199).
\end{acknowledgments}

\bibliography{Refs}

\appendix*
\section{End Matter}
\emph{Generalized Boltzmann equation---}We outline the derivation of Eqs.~\eqref{eq:kinetic_velocities}~and~\eqref{eq:kernel}. Following the Keldysh field theory approach of Refs.~\cite{Hosseinabadi_2026,mikheev2026viscous}, by resumming the infrared-divergent pairing diagrams contributing to the 4-point vertex, we obtain
\begin{equation}
    \partial_t n_k + \partial_k \epsilon_k \, \partial_x n_k(x,t) = -\int_{-\pi}^{+\pi} \Gamma_\mathrm{eff}(k,p)\, n_k n_p\,\frac{\dd p}{2\pi},
\end{equation}
where $\epsilon_p = -2J\cos{p}$, and $\Gamma_\mathrm{eff}(k,p)$ is given by
\begin{equation}\label{eq:gamma_eff}
    \Gamma_\mathrm{eff}(k,p) = \frac{4\Gamma}{\abs{1+i\Gamma \Pi^R(k,p)/2}^2}.
\end{equation}
$\Pi^R(k,p)$ is the bare two-particle Green's function,
\begin{equation}
    \Pi^R\left(\frac{q}{2}+k,\frac{q}{2}-k\right)=\int_{-\pi}^{+\pi} \frac{2}{E(q,k)-E(q,p)+i0^+}\frac{\dd p}{2\pi}.
\end{equation}
$q$ is the pair's total momentum, $p$ is their relative momentum, and $E(q,p)$ is their total energy
\begin{equation}
    E(q,p)=\epsilon_{q/2+p} + \epsilon_{q/2-p}.
\end{equation}
After evaluating the integral we obtain
\begin{equation}
    \Pi^R\left(\frac{q}{2}+k,\frac{q}{2}-k\right) = - \frac{i}{2J\cos(q/2)\abs{\sin{k}}},
\end{equation}
except for $q=\pi$, for which the result is divergent and leads to a vanishing kernel at $k+p=\pi$. Since this is an isolated point in a continuum of modes (in the thermodynamic limit), we can safely ignore it. The expression for $\Pi^R$ can be written in terms of the velocities of the incoming particles as
\begin{equation}\label{eq:PiR_vs_v}
    \Pi^R\left(k,p\right) =-\frac{i}{J\abs{v_k-v_p}},
\end{equation}
where $v_k=\sin{k}$ is the dimensionless velocity. The divergence of $\Pi^R$ for $k\to p$ in one dimension is the origin of fluctuation-dominated kinetics in the continuum limit~\cite{Hosseinabadi_2026}. We also note that Eq.~\eqref{eq:PiR_vs_v} holds only for nearest-neighbor hopping, and for a general dispersion relation, extra momentum branches can contribute to $\Pi^R$. After substituting Eq.~\eqref{eq:PiR_vs_v} into Eq.~\eqref{eq:gamma_eff}, we obtain
\begin{equation}
    \Gamma_\mathrm{eff}(k,p) = \frac{4\Gamma \abs{v_k-v_p}^2}{\left(\Gamma/2J + \abs{v_k-v_p}\right)^2},
\end{equation}
which can be identified with $\mathcal{K}(v_k-v_p)$ given in Eq.~\eqref{eq:kernel} of the main text. In the next step, we change the integration variable to the velocity. This leads to Eq.~\eqref{eq:kinetic_velocities}, where the factor $1/\sqrt{1-v'^2}$ is the Jacobian of the transformation from momentum variables to velocity variables.

\emph{Solving coarsening dynamics---}We write the distributions
of right- and left-moving particles as
\begin{equation}\label{eq:n_nf}
    n_\pm(v,x,t)=\sqrt{1-v_\infty^2}\,
    n_\pm(x,t)f_\pm(v\mp v_\infty,x,t),
\end{equation}
where $f_\pm(u,x,t)$ is even in $u$ and sharply localized near
$u=0$. Approximating the velocity density of states by its value
at the packet centers, Eq.~\eqref{eq:n_vs_nv} gives the normalization
condition
\begin{equation}\label{eq:f_pm_normal}
    \int_{-\infty}^{+\infty}
    f_\pm(u,x,t)\,\frac{\dd u}{2\pi}=1.
\end{equation}
Substituting Eq.~\eqref{eq:n_nf} into
Eq.~\eqref{eq:ndot_decomp} and integrating over $v$, we obtain
\begin{multline}\label{eq:n_dot_twovel}
    \left(\partial_t\pm 2Jv_\infty\partial_x\right)n_\pm(x,t)
    =-\mathcal{K}(2v_\infty)n_-(x,t)n_+(x,t)\\
    -2\Gamma_\mathrm{Zeno}C_\pm(x,t)n_\pm(x,t)^2,
\end{multline}
where
\begin{equation}
    C_\pm(x,t)=\int_{-\infty}^{+\infty}
    u^2f_\pm(u,x,t)\,\frac{\dd u}{2\pi}
\end{equation}
is the variance of each packet. Using
Eq.~\eqref{eq:n_dot_twovel} in Eq.~\eqref{eq:ndot_decomp}
then yields
\begin{equation}
    \left(\partial_t\pm 2Jv_\infty\partial_x\right)f_\pm
    =-\Gamma_\mathrm{Zeno}(u^2-C_\pm)n_\pm f_\pm.
\end{equation}
This equation can be solved using the method of characteristics to get
\begin{multline}\label{eq:f_pm_sol}
    f_\pm(u,x,t)=f_\pm(u,x\mp 2Jv_\infty t,0) e^{-Q_\pm(x,t)u^2}\\ \times e^{\Gamma_\mathrm{Zeno}\int_0^t C_\pm(x\mp 2Jv_\infty (t-s),s)\,n_\pm (x\mp 2Jv_\infty (t-s),s)\,\dd s},
\end{multline}
with
\begin{equation}
    Q_\pm(x,t)=\Gamma_\mathrm{Zeno}\int_0^t
    n_\pm\!\left(x\mp 2Jv_\infty(t-s),s\right)\,\dd s.
\end{equation}
To eliminate the exponential contribution in the second line of Eq.~\eqref{eq:f_pm_sol}, we use the normalization condition [Eq.~\eqref{eq:f_pm_normal}] to obtain
\begin{equation}
    f_\pm(u,x,t)=
    \frac{
    f_\pm(u,x\mp 2Jv_\infty t,0)e^{-Q_\pm(x,t)u^2}
    }{
    \displaystyle\int_{-\infty}^{+\infty}
    f_\pm(u',x\mp 2Jv_\infty t,0)
    e^{-Q_\pm(x,t)u'^2}\,\frac{\dd u'}{2\pi}
    }.
\end{equation}
For an initial profile that is smooth and nonzero near $u=0$,
the factor $e^{-Q_\pm u^2}$ selects an increasingly narrow
velocity interval as $Q_\pm$ grows. In the limit
$Q_\pm\to\infty$, the normalized packet therefore approaches
a Gaussian on its shrinking width scale. Motivated by this
asymptotic form, we choose spatially uniform Gaussian initial
profiles with variances $w_{0,\pm}^2$. This choice leaves the
initial densities $n_\pm(x,0)$ free to fluctuate spatially.
The packet profiles then remain Gaussian, with
\begin{equation}
    C_\pm(x,t)=
    \frac{w_{0,\pm}^2}
    {1+2w_{0,\pm}^2Q_\pm(x,t)}.
\end{equation}
Together with
$\left(\partial_t\pm 2Jv_\infty\partial_x\right)Q_\pm
=\Gamma_\mathrm{Zeno}n_\pm$
and $Q_\pm(x,0)=0$, this expression closes
Eq.~\eqref{eq:n_dot_twovel} and allows efficient numerical
integration.

As a consistency check, consider the absence of both streaming
and interpacket losses. At long times,
$C_\pm\simeq 1/(2Q_\pm)$, and the density obeys the
scale-invariant equation
\begin{equation}
    \partial_t n_\pm(t)\simeq
    -\frac{n_\pm(t)^2}
    {\displaystyle\int_0^t n_\pm(s)\,\dd s}.
\end{equation}
Substituting the ansatz $n_\pm(t)\sim t^{-\alpha}$ gives $\alpha=1/2$, as expected~\cite{Rossini_2021}.

\end{document}